\documentclass[%
 reprint,
preprintnumbers,
 amsmath,amssymb,
 aps,
prc,
]{revtex4-2}

\usepackage[table,x11names]{xcolor} 
\usepackage{graphicx}
\usepackage{dcolumn}
\usepackage{bm}
\usepackage{soul} 
\usepackage[normalem]{ulem} 
\usepackage[mathlines]{lineno}

\definecolor{darkgreen}{rgb}{0,0.45,0}
\newcommand{\red}[1]{\textcolor{red}{#1}}
\newcommand{\blue}[1]{\textcolor{blue}{#1}}
\newcommand{\green}[1]{\textcolor{darkgreen}{#1}}
\newcommand{\magenta}[1]{\textcolor{magenta}{#1}}

\soulregister\textcolor{2}
\soulregister\red{1}
\soulregister\blue{1}
\soulregister\green{1}
\soulregister\magenta{1}

\newcommand{\Ve}[1]{\ensuremath{\boldsymbol{#1}}}
\newcommand{\be}{\begin{equation}}
\newcommand{\ee}{\end{equation}}
\newcommand{\eq}[1]{\begin{align}#1\end{align}}
\usepackage{braket}

\newcommand{\nucl}[2]{{}^{#1}\mathrm{#2}}
\newcommand{\config}[3]{\left[\nucl{16}{C}({#1}^+)\otimes {#2}_{{#3}/2}\right]}
\newcommand{\conf}[3]{\left[{#1}^+\otimes {#2}_{{#3}/2}\right]}
\newcommand{\nc}{{n\mathrm{c}}}
\newcommand{\orc}{\hat{\Ve \xi}} 
\newcommand{\bmt}[2]{B(\mathrm{M1}; {#1}/2^+ \to {#2}/2^+)}

\begin{document}
\preprint{NITEP 290}
\title{Suppression of inelastic scattering and M1 transitions in low-lying states of $^{17}$C}

\author{Shin Watanabe}
\email{s-watanabe@gifu-nct.ac.jp}
\affiliation{National Institute of Technology (KOSEN), Gifu College, Motosu 501-0495, Japan}
\affiliation{RIKEN Nishina Center, Wako 351-0198, Japan}

\author{Takenori Furumoto}
\affiliation{College of Education, Yokohama National University, Yokohama 240-8501, Japan}

\author{Wataru Horiuchi}
\affiliation{Department of Physics, Osaka Metropolitan University, Osaka 558-8585, Japan}
\affiliation{Nambu Yoichiro Institute of Theoretical and Experimental Physics (NITEP), Osaka Metropolitan University, Osaka 558-8585, Japan}
\affiliation{RIKEN Nishina Center, Wako 351-0198, Japan}

\author{Tadahiro Suhara}
\affiliation{National Institute of Technology (KOSEN), Matsue College, Matsue 690-8518, Japan}

\author{Yasutaka Taniguchi}
\affiliation{Department of Computer Science, Fukuyama University, Fukuyama 729-0292, Japan}
\affiliation{RIKEN Nishina Center, Wako 351-0198, Japan}

\date{\today}

\begin{abstract}
\begin{description}
\item[Background] The low-lying states of the neutron-rich odd nucleus $^{17}$C are often described
in terms of the coupling between a valence neutron and a $\nucl{16}{C}$ core.
Experimentally, the $(p,p')$ population of the $J^\pi=1/2^+$ state is strongly suppressed, and the M1 transitions among the low-lying states are strongly hindered. The underlying mechanism remains unclear.
\item[Purpose] We clarify the mechanisms underlying the suppressed $(p,p')$ population and the hindered M1 transitions by using a framework that simultaneously accounts for core deformation and valence-neutron dynamics.
\item[Method] We describe the low-lying states of $^{17}$C using the particle-rotor model (PRM), in which a valence neutron is coupled to the rotation of the $^{16}$C core. Using the resulting PRM wave functions, we calculate cross sections for proton inelastic scattering within the distorted-wave Born approximation and evaluate the M1 strengths to the $3/2^+$ ground state.
\item[Results]
The PRM reproduces the level scheme of the low-lying states of $^{17}$C.
The dominant components of the $3/2^+$, $1/2^+$, and $5/2^+$ states are $\config{2}{d}{5}$, $\config{0}{s}{1}$, and $\config{0}{d}{5}$, respectively.
The calculated inelastic cross section to the $1/2^+$ state is much smaller than that to the $5/2^+$ state, and the M1 transitions are strongly hindered.
\item[Conclusions]
These two different features are explained in terms of the dominant configurations of the states involved.
In the proton inelastic scattering, the $3/2^+\!\to\!1/2^+$ excitation is suppressed because the dominant components differ in both their core and valence-neutron configurations and thus cannot be connected by one-step transitions.
The M1 transitions are hindered because the dominant components of the relevant states are not directly connected.
These mechanisms provide complementary information and offer a useful means of probing configuration mixing induced by core deformation.
\end{description}
\end{abstract}


\maketitle


\section{Introduction}

Deformation is a fundamental concept in nuclear physics.
The breaking of spherical symmetry gives rise to collective rotational motion, 
leading to characteristic energy spectra, large in-band E2 transition strengths, 
and other phenomena across a wide region of the nuclear chart~\cite{Bohr75_I,Bohr75_II,Ben03}.
In a deformed mean-field potential, collective and single-particle motion, and their coupling play essential roles in determining nuclear structure.
When an odd nucleus is viewed as a system consisting of a deformed core and a valence nucleon, their coupling gives rise to a variety of excitation modes. Such systems provide an ideal testing ground for investigating the competition between collective motion of the core and single-particle behavior of the valence nucleon.

In weakly bound nuclei, a valence nucleon often has a spatially extended wave function and couples more weakly to collective motion of the core.
Low-lying states are therefore described as mixtures of configurations built from different core states and valence-nucleon orbitals.
This picture has been successfully applied to several neutron-rich nuclei, including $^{11}$Be, $^{17,19}$C, $^{31}$Ne, and $^{37}$Mg~\cite{Nun96,Ham07,Ura11,Ura12,Ura17,Mor12,Mor12-2,Lay12,Lay16,Chi23,Pun23,Pun25,Suh25}.
Establishing direct links between the underlying structure and experimental observables remains 
an important subject of ongoing research.

The neutron-rich nucleus $^{17}$C is of particular interest because it exhibits several low-lying states with similar energies but markedly different structures.
Experimentally, three bound positive-parity states with $J^\pi = 3/2^+$ (ground state), $1/2^+$, and $5/2^+$ lie in a narrow energy region below the neutron threshold.
In addition, the $7/2^+$ and $9/2^+$ resonances have been observed up to 3~MeV above the threshold.
Proton inelastic scattering populates the $5/2^+$ state strongly, whereas the $1/2^+$ state is populated only weakly~\cite{Ele05}.
This contrast indicates that the dominant configurations of the $5/2^+$ and $3/2^+$ states are similar, while that of the $1/2^+$ state differs substantially.
In addition, the M1 transitions $1/2^+ \to 3/2^+$ and $5/2^+ \to 3/2^+$ are hindered by more than an order of magnitude relative to the Weisskopf unit~\cite{Suz08,Sma15}.
The weak $1/2^+ \to 3/2^+$ transition strength supports the view that the $1/2^+$ and $3/2^+$ states have distinct structures. Likewise, the weak $5/2^+ \to 3/2^+$ transition indicates significant structural differences between the $5/2^+$ and $3/2^+$ states, despite the strong population of the $5/2^+$ state in proton inelastic scattering.
These observations show that proton inelastic scattering and M1 transitions probe different aspects of the low-lying structure.
Clarifying the link between the underlying configurations and these contrasting transition patterns remains an open problem.

The low-lying structure of $^{17}$C has been investigated using several microscopic approaches.
A shell-model study has addressed the anomalously small $B(\mathrm{M1};1/2^+\rightarrow 3/2^+)$ value by improving tensor component of the effective interaction and introducing monopole corrections in the isospin $T=1$ channel~\cite{Suz08_SM}.
A microscopic cluster model has suggested that the weakly bound $1/2^+$ state has a halo-like structure dominated by an $s$-wave valence neutron~\cite{Chi23}.
More recently, an antisymmetrized molecular dynamics calculation has provided a microscopic description of the low-lying states by treating deformation, core excitation, and the motion of the valence neutron~\cite{Suh25}.
Despite these efforts, no conclusive interpretation has linked the structures of the low-lying states in $\nucl{17}{C}$ to the contrasting experimental patterns in proton inelastic scattering and the hindered M1 transitions.
In particular, a single framework has not yet provided a consistent explanation of the strong population of the $5/2^+$ state and the suppressed population of the $1/2^+$ state in proton inelastic scattering, together with the hindered M1 transitions.

In this paper, we address this issue by employing the particle-rotor model (PRM)~\cite{Bohr75_II,Nun96,Ura11}.
The PRM treats core rotation and its coupling to a valence neutron explicitly, 
providing a transparent description of low-lying states in odd nuclei.
We calculate the low-lying states of $^{17}$C and use the resulting wave functions in proton inelastic scattering within the extended distorted-wave Born approximation (XDWBA)~\cite{Mor12,Mor12-2}, which explicitly accounts for core excitation in reaction processes.
We also evaluate M1 transitions using the same wave functions, enabling a direct comparison between reaction and electromagnetic probes.

This paper is organized as follows. Section~\ref{sec:framework} describes the theoretical framework, 
including the Hamiltonian and wave functions of $^{17}$C, proton inelastic scattering, and M1 transitions. Section~\ref{sec:structure} presents the calculated structure of the low-lying states. Sections~\ref{sec:inel} and \ref{sec:BM1} present the results for proton inelastic scattering and M1 transitions, respectively. Finally, 
Sec.~\ref{sec:conclusion} summarizes the main findings and presents our conclusion.

\section{Framework}
\label{sec:framework}
\subsection{Hamiltonian and wave functions of $\nucl{17}{C}$}\label{sec:hp}

We describe the wave functions of the low-lying states of $\nucl{17}{C}$ within the PRM~\cite{Bohr75_II,Nun96,Ura11}. The PRM treats the rotation of the $\nucl{16}{C}$ core and its coupling to the valence neutron explicitly.
The Hamiltonian of $\nucl{17}{C}$ is denoted by
\be
h_P = h_\mathrm{c} + T_\nc + V_{n\mathrm{c}},\label{eq:hp}
\ee
where $h_\mathrm{c}$ is the Hamiltonian of the core, $T_\nc$ is the relative kinetic energy operator, and $V_{n\mathrm{c}}$ is the interaction between the valence neutron and the core.
Since $\nucl{17}{C}$ serves as the projectile in the proton-scattering calculations considered below, $h_P$ is hereafter referred to as the projectile Hamiltonian.
We assume an axially symmetric, rigid intrinsic shape for the $\nucl{16}{C}$ core and use a constant moment of inertia $\mathcal{J}_\mathrm{c}$ as an adjustable parameter to reproduce the $2^+_1$ excitation energy of the core.
The axial symmetry allows the core wave function to be labeled by the orientation $\hat{\Ve \xi}$ of the symmetry axis.
We take $\hat{\Ve \xi}$ as the collective coordinate and set the overlap of intrinsic wave functions with different orientations to zero, which is justified in the large-deformation (strong-coupling) limit~\cite{Bohr75_II,Rob12}.

We write the neutron-core interaction as the sum of a deformed Woods-Saxon potential $V_\mathrm{def}$ and a spherical spin-orbit term $V_{\ell s}$
\begin{align}
V_{n\mathrm{c}}({\Ve r},{\orc})
=&V_\mathrm{def}({\Ve r},{\orc})+V_{\ell s}(r){\Ve \ell}\cdot{\Ve s},\\
V_\mathrm{def}({\Ve r},{\orc})
=&\frac{V_\mathrm{def}^{(0)}}{1+\exp\left[\frac{r-R(\theta_{n\mathrm{c}})}{a}\right]},\\
V_{\ell s}(r)
=&-0.44\times (1.27~\mathrm{fm})^2  \nonumber\\
&\times\frac{1}{r}\frac{d}{dr}
\left[\frac{V_\mathrm{def}^{(0)}}{1+\exp\left(\frac{r-R_0}{a}\right)}\right],\\
R(\theta_{n\mathrm{c}})=&R_0[1+\beta_2Y_{20}(\theta_{n\mathrm{c}})],\label{eq:R_cp}
\end{align}
where ${\Ve r}$ is the neutron-core relative coordinate, 
${\Ve \ell}$ and ${\Ve s}$ are the relative orbital angular momentum
and the spin of the valence neutron, respectively.
The parameters $V_\mathrm{def}^{(0)}$, $R_0$, and $a$ are the potential depth, radius, and diffuseness, respectively.
The angle $\theta_{n\mathrm{c}}$ between the valence-neutron direction and the core symmetry axis is defined by $\cos\theta_{n\mathrm{c}}=\hat{\Ve r}\cdot{\orc}$.
We choose the deformation parameter $\beta_2$ to be consistent with the core moment of inertia $\mathcal{J}_\mathrm{c}$ (see Appendix~\ref{sec:moment-inertia}).
We adjust $V_\mathrm{def}^{(0)}$, $R_0$, and $a$ to reproduce the energy spectrum of the low-lying states in $^{17}$C.

We expand the $^{17}$C wave functions $\Psi_{JM}({\Ve r},{\orc})$, with total angular momentum $J$ and its projection $M$, in channel basis functions $\Phi^{\ell j I}_{JM}(\hat{\Ve r},{\orc})$
\be
\Psi_{JM}({\Ve r},{\orc})
=\sum_{\ell j I}R_{\ell j I}(r)\Phi^{\ell j I}_{JM}(\hat{\Ve r},{\orc}).
\label{eq:tot-wf-17C}
\ee
Here, $\ell$ and $j$ are the orbital and total angular momenta of the valence neutron, respectively, and $I$ is the spin of the $\nucl{16}{C}$ core.
We restrict $I$ to even values to satisfy the $R$-symmetry~\cite{Bohr75_II}.
We obtain the radial wave functions $R_{\ell j I}(r)$ by solving the coupled-channel equations after projecting out Pauli-forbidden components,
which correspond to Nilsson orbitals at or below the core Fermi level~\cite{Wat24_def-PF}.
We use the Gaussian expansion method~\cite{Hiy03} to obtain both bound and resonant states, the latter being described in the bound-state approximation~\cite{Mat03}.

\subsection{Proton inelastic scattering}
\label{sec:XDWBA}

We calculate proton inelastic scattering cross sections on $\nucl{17}{C}$ within the XDWBA, which treats the intrinsic degrees of freedom $\orc$ of the $\nucl{16}{C}$ core explicitly~\cite{Mor12,Mor12-2}.
We treat the reaction as a three-body system ($\nucl{16}{C}+n+p$) with the total Hamiltonian
\eq{
H &= T_p + V_{n p} + V_{\mathrm{c} p} + h_P,
\label{eq:H-XDWBA}
}
where $T_p$ is the kinetic energy operator for the relative motion between the projectile and the target proton,
and $V_{n p}$ and $V_{\mathrm{c} p}$ are the interactions between the target proton 
and the valence neutron and the core, respectively.

For the interaction between the valence neutron and the proton, $V_{np}$, we adopt a central Gaussian potential
\be
V_{np}(R_{np})=V_{np}^{(0)}
\exp\left[-\left(R_{np}/a_{np}\right)^2\right],
\ee
where $R_{np}$ is the relative distance between the valence neutron and the proton. We take the depth and range parameters to be $V_{np}^{(0)}=-45$~MeV and $a_{np}=1.484$~fm, respectively~\cite{Mor12}. This parameter set approximately reproduces the breakup cross sections for $\nucl{11}{Be}$ on a proton target obtained from Faddeev calculations using the realistic CD Bonn interaction~\cite{Mac01}.
This interaction has been widely used in XDWBA calculations of proton scattering of 
$\nucl{11}{Be}$ and $\nucl{19}{C}$ at intermediate energies (see, e.g., Refs.~\cite{Mor12,Lay16} for further details).

To account for deformation of the $\nucl{16}{C}$ core, 
we employ a core-proton interaction as
\eq{
V_{\mathrm{c}p}({\Ve R}_{\mathrm{c}p},{\orc})
=V_\mathrm{fld}\left(\frac{R_{\mathrm{c}p}}{1+\beta_2Y_{20}(\theta_{\mathrm{c}p})}\right),\label{eq:Vcp_fld}
}
where ${\Ve R}_{\mathrm{c}p}$ is the relative coordinate between the core and the target proton,
and $\theta_{\mathrm{c}p}$ is defined by $\cos\theta_{\mathrm{c}p}=\hat{\Ve R}_{\mathrm{c}p}\cdot\orc$.
The function $V_\mathrm{fld}$ is a spherical optical potential for nucleon-nucleus scattering, applicable in the energy range 50--400~MeV~\cite{Fur19}.

The interaction $V_{\mathrm{c}p}({\Ve R}_{\mathrm{c}p},\orc)$ depends on ${\Ve R}_{\mathrm{c}p}={\Ve R}-{\Ve r}/17$ and on $\orc$, where ${\Ve R}$ is the relative coordinate between the projectile and the target proton.
To clarify the respective roles of the central and noncentral parts of $V_{\mathrm{c}p}$ in inelastic scattering,
we express $V_{\mathrm{c}p}$ in terms of a multipole expansion in $\orc$, 
following Ref.~\cite{Mor12}:
\begin{align}
    V_{\mathrm{c}p}({\Ve R}_{\mathrm{c}p},{\orc}) =& \sum_{\lambda \mu} V^{(\lambda\mu)}_{\mathrm{c}p}({\Ve R}_{\mathrm{c}p}) Y_{\lambda \mu}(\orc)\nonumber\\
    =& \frac{1}{\sqrt{4\pi}}V^{(00)}_{\mathrm{c}p}(R_{\mathrm{c}p}) + \sum_{\lambda > 0, \mu} V^{(\lambda\mu)}_{\mathrm{c}p}({\Ve R}_{\mathrm{c}p}) Y_{\lambda \mu}(\orc).
\end{align}
The first term can be treated using standard techniques employed in the continuum-discretized coupled-channels (CDCC) method~\cite{Kam86,Aus87,Hag22}, whereas the treatment of the second term involves a more complicated double multipole expansion.
To simplify the numerical calculations for the second term, we apply the no-recoil approximation~\cite{Mor12}, ${\Ve R}_{\mathrm{c}p}\approx{\Ve R}$,
which is valid in this mass region~\cite{Mor12_non-recoil}: 
\begin{equation}
    V_{\mathrm{c}p}({\Ve R}_{\mathrm{c}p},{\orc}) \approx \frac{1}{\sqrt{4\pi}}V^{(00)}_{\mathrm{c}p}( R_{\mathrm{c}p}) + \sum_{\lambda > 0, \mu} V^{(\lambda\mu)}_{\mathrm{c}p}({\Ve R}) Y_{\lambda \mu}(\orc).
\end{equation}
The first and second terms on the right hand side act on the valence-neutron and core degrees of freedom, respectively.
We then define
\begin{align}
    V_\mathrm{val}(\Ve{R}, \Ve{r}) =& ~V_{np}(R_{np}) + \frac{1}{\sqrt{4\pi}}V^{(00)}_{\mathrm{c}p}(R_{\mathrm{c}p}),\\
    V_\mathrm{core}(\Ve{R}, \orc) =& \sum_{\lambda > 0, \mu} V^{(\lambda\mu)}_{\mathrm{c}p}({\Ve R}) Y_{\lambda \mu}(\orc),\label{eq:vcore}
\end{align}
so that Eq.~\eqref{eq:H-XDWBA} becomes
\begin{equation}
H \approx T_p + V_\mathrm{val} + V_\mathrm{core} + h_P.
\end{equation}

Within the XDWBA, we write the inelastic scattering amplitude as a $T$ matrix,
\begin{equation}
T^{J_f M_f, J_i M_i}
= T_{\mathrm{val}}^{J_f M_f, J_i M_i} + T_{\mathrm{core}}^{J_f M_f, J_i M_i},
\end{equation}
where $T_{\mathrm{val}}^{J_f M_f, J_i M_i}$ and $T_{\mathrm{core}}^{J_f M_f, J_i M_i}$ are the contributions driven by the valence neutron and the core, respectively:
\begin{align}
&
\left\{
\begin{matrix}
T_{\mathrm{val}}^{J_f M_f, J_i M_i} \\
T_{\mathrm{core}}^{J_f M_f, J_i M_i} 
\end{matrix}
\right\}
\nonumber\\
=& \Bra{
\chi_{\Ve K}^{(-)}(\Ve R)\Psi_{J_f M_f}(\Ve r,\orc)}
\left\{
\begin{matrix}
V_\mathrm{val}\\
V_\mathrm{core}
\end{matrix}
\right\}
\Ket{\chi_{\Ve K_0}^{(+)}(\Ve R)\,
\Psi_{J_i M_i}(\Ve r,\orc)
},
\label{eq:Tfi-XDWBA}
\end{align}
where $\chi_{\Ve K_0}^{(+)}$ and $\chi_{\Ve K}^{(-)}$ are the incoming and outgoing distorted waves with asymptotic momenta $\Ve K_0$ and $\Ve K$, respectively.
The wave functions $\Psi_{J_i M_i}$ and $\Psi_{J_f M_f}$ represent the initial (ground) and final states of $^{17}$C, respectively.

For convenience, we separate the contributions of the valence neutron and core to the cross sections
\begin{align}
\frac{d\sigma_{\mathrm{tot}}}{d\Omega}
&=\frac{\gamma}{2J_i+1}\sum_{M_f M_i}\left|
T_{\mathrm{val}}^{J_f M_f,J_i M_i}+T_{\mathrm{core}}^{J_f M_f,J_i M_i}\right|^2 ,\label{eq:sig_tot}\\
\frac{d\sigma_{\mathrm{val}}}{d\Omega}
&=\frac{\gamma}{2J_i+1}\sum_{M_f M_i}\left|T_{\mathrm{val}}^{J_f M_f,J_i M_i}\right|^2 ,\label{eq:sig_val}\\
\frac{d\sigma_{\mathrm{core}}}{d\Omega}
&=\frac{\gamma}{2J_i+1}\sum_{M_f M_i}
\left|T_{\mathrm{core}}^{J_f M_f,J_i M_i}\right|^2.\label{eq:sig_core}
\end{align}
Here, $\gamma = (2\pi)^4 \mu^2/\hbar^4 \times v_f/v_i$ is the common kinematical factor, with $\mu$ being the reduced mass of the projectile–target system and $v_i$ and $v_f$ the initial and final relative velocities, respectively.
The total cross section is not 
given by the simple sum of the two partial cross sections because of the interference between the corresponding amplitudes.

\subsection{M1 transition}\label{sec:M1}
We calculate M1 transition strengths to probe the configurations of $^{17}$C.
For this core-neutron system, we write the M1 operator $M_{1\mu}$ as (see Appendix~\ref{sec:grel})
\be
M_{1\mu}
=\sqrt{\frac{3}{4\pi}}\,\mu_N
\left(g_s^{(n)} s^{(1)}_\mu + g_\ell^{(\mathrm{rel})} \ell^{(1)}_\mu\right) + M^{(\mathrm{c})}_{1\mu},
\ee
where $\mu_N$ is the nuclear magneton.
The operators $s^{(1)}_\mu$ and $\ell^{(1)}_\mu$ are rank-1 spherical tensor operators for the neutron spin and the relative orbital angular momentum, respectively.
Here, $g_s^{(n)}$ is the neutron spin $g$ factor and $g_\ell^{(\mathrm{rel})}$ is an effective orbital $g$ factor.
The term $M^{(\mathrm{c})}_{1\mu}$ is the M1 operator acting only on the core, 
and its contribution is not included in the present model.


\section{Structure of low-lying states}
\label{sec:structure}

\begin{figure}[tbp]
\includegraphics[width=0.25\textwidth,clip]{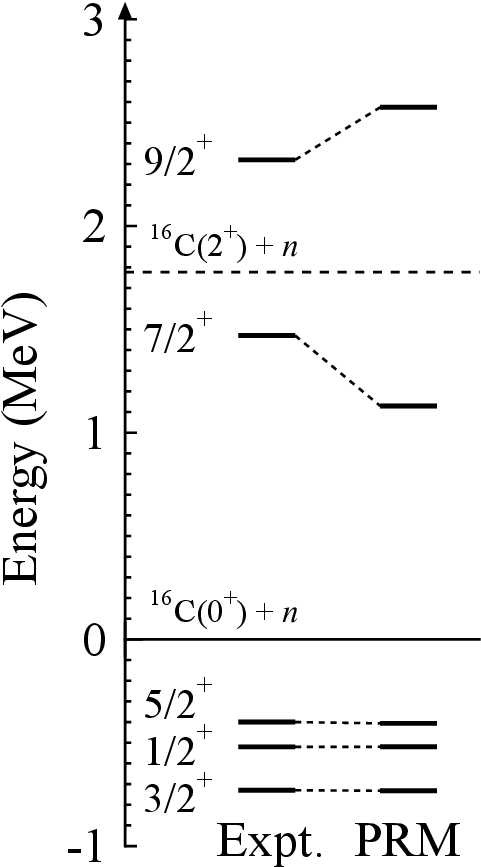}
\caption{Level scheme of the positive-parity states in $^{17}$C relative to the neutron separation energy.
Experimental data are taken from Refs.~\cite{NNDC,Dat03,Ele05,Boh07,Sat08}.
}
\label{fig:energy_spectrum}
\end{figure}

Figure~\ref{fig:energy_spectrum} shows the level scheme of the low-lying positive-parity states in $^{17}$C.
We set the core moment of inertia to $\mathcal{J}_\mathrm{c} = 1.70~\hbar^2/\mathrm{MeV}$ to reproduce the energy of the $2_1^+$ state in $\nucl{16}{C}$.
We then take the corresponding deformation parameter as $\beta_2 = 0.41$, assuming a prolate shape ($\beta_2>0$) as suggested by microscopic calculations~\cite{Bab14}.
For the $\nucl{16}{C}$ core, we include the $0^+$, $2^+$, $4^+$, $6^+$, and $8^+$ states.
We adjust $V_\mathrm{def}^{(0)} = -79.60~\mathrm{MeV}$, $R_0 = 2.19~\mathrm{fm}$, and $a = 0.65~\mathrm{fm}$ to reproduce the bound $3/2^+$, $1/2^+$, and $5/2^+$ states in $\nucl{17}{C}$.
With this parameter set, the PRM reproduces the energies of these bound states well.
The $7/2^+$ and $9/2^+$ resonant states have been observed experimentally~\cite{Sat08}, 
and our results reproduce their resonance energies within 0.4 MeV.
This agreement supports a picture of a deformed core and a weakly bound valence neutron for the low-lying states in $\nucl{17}{C}$. 

\begin{figure}[tbp]
\includegraphics[width=0.45\textwidth,clip]{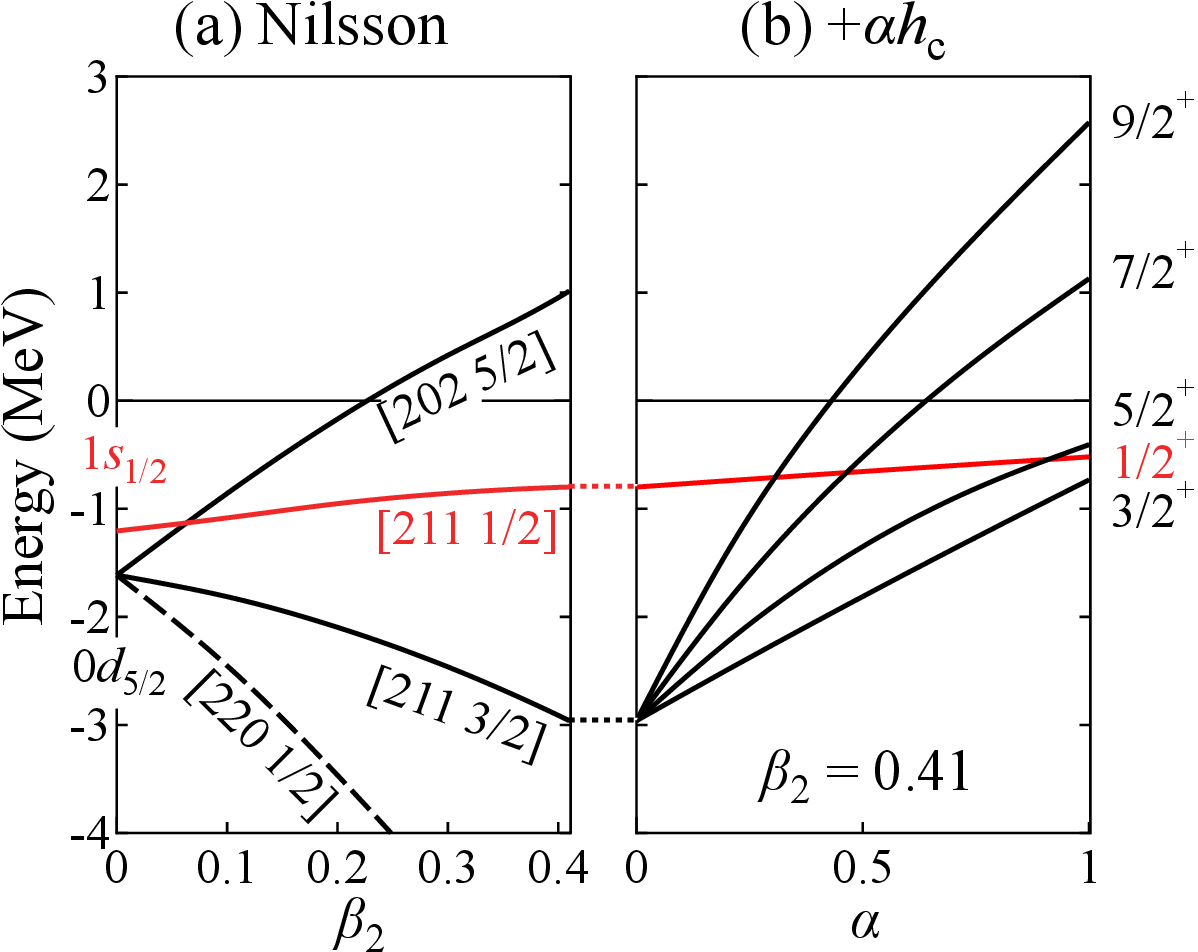}
\caption{Energies of (a) Nilsson orbitals for neutrons as a function of the core deformation $\beta_2$ and (b) eigenstates at $\beta_2=0.41$ as functions of the strength $\alpha$ of the core Hamiltonian $h_\mathrm{c}$ in $\nucl{17}{C}$.}
\label{fig:Nilsson_alpha}
\end{figure}

To understand the properties of the low-lying states in $\nucl{17}{C}$, we first investigate their intrinsic structure.
Figure~\ref{fig:Nilsson_alpha}(a) shows the energies of Nilsson orbitals for neutrons as a function of the quadrupole deformation parameter $\beta_2$. We obtain these curves by setting $h_{\mathrm{c}}=0$ in Eq.~\eqref{eq:hp}.
The plot covers the range from the spherical limit ($\beta_2=0$) to $\beta_2=0.41$.
As in the standard Nilsson picture~\cite{Ham07}, the [220~1/2], [211~3/2], and [202~5/2] orbitals originate from the $0d_{5/2}$ orbital, whereas the [211~1/2] orbital originates from the $1s_{1/2}$ orbital.
The [220~1/2] orbital (dashed line) corresponds to the Fermi level in $\nucl{16}{C}$.
This orbital and all lower-lying orbitals are excluded as Pauli-forbidden states.
The [211~3/2] orbital is then the lowest available orbital in $\nucl{17}{C}$, and it becomes slightly more bound as deformation increases.
At $\beta_2\simeq 0.1$, a level crossing occurs between the [202~5/2] and [211~1/2] orbitals.
With increasing deformation the [202~5/2] orbital rises in energy, 
whereas the [211~1/2] orbital remains nearly constant.
Because the [202~5/2] orbital has an oblate character, it couples more weakly to a prolate deformed core.
The [211~1/2] orbital is dominated by an $s$-wave component and is therefore relatively insensitive to the deformation of the potential.
Consequently, at the physical deformation ($\beta_2=0.41$) we take in this model, 
the [211~1/2] orbital becomes the second lowest available orbital.

Figure~\ref{fig:Nilsson_alpha}(b) shows the energies of $\nucl{17}{C}$ as functions of the scaling factor $\alpha$ for the core Hamiltonian $h_{\mathrm{c}}$ at $\beta_2=0.41$ ($0\le\alpha\le 1$). We obtain these curves by replacing $h_\mathrm{c}$ with $\alpha h_\mathrm{c}$ in Eq.~\eqref{eq:hp}.
The limit $\alpha=0$ corresponds to an infinite moment of inertia for the $\nucl{16}{C}$ core. 
The rigid rotor energy then vanishes because it scales inversely with the moment of inertia.
The case $\alpha=1$ is the physical point.
At $\alpha=0$, the $3/2^+$, $5/2^+$, $7/2^+$, and $9/2^+$ states are degenerate, and their energy coincides with that of the [211~3/2] Nilsson orbital at $\beta_2=0.41$. This degeneracy provides a clear indication of the Nilsson orbital to which these states belong. 
In contrast, the $1/2^+$ state coincides with the [211~1/2] Nilsson orbital.
The [211~3/2] orbital contains no $J=1/2$ component, whereas the [211~1/2] orbital is dominated by $J=1/2$ components, indicating that the $1/2^+$ state originates from the [211~1/2] Nilsson orbital.
The common intrinsic structure of the $3/2^+$, $5/2^+$, $7/2^+$, and $9/2^+$ states at $\alpha=0$ supports a rotational band with $K^\pi=3/2^+$.
For $\alpha>0$, the energies increase because the $2^+$ and $4^+$ components of the $\nucl{16}{C}$ core contribute with their excitation energies.
Across the entire range of $\alpha$, the $3/2^+$ state remains the lowest. Near $\alpha=1$, 
a level crossing of the $5/2^+$ and $1/2^+$ states occurs,
and the $1/2^+$ state becomes the first excited state.
This inversion is essential for reproducing the experimental level ordering and shows that core deformation and excitation are crucial.

\begin{figure}[tbp]
\includegraphics[width=0.45\textwidth,clip]{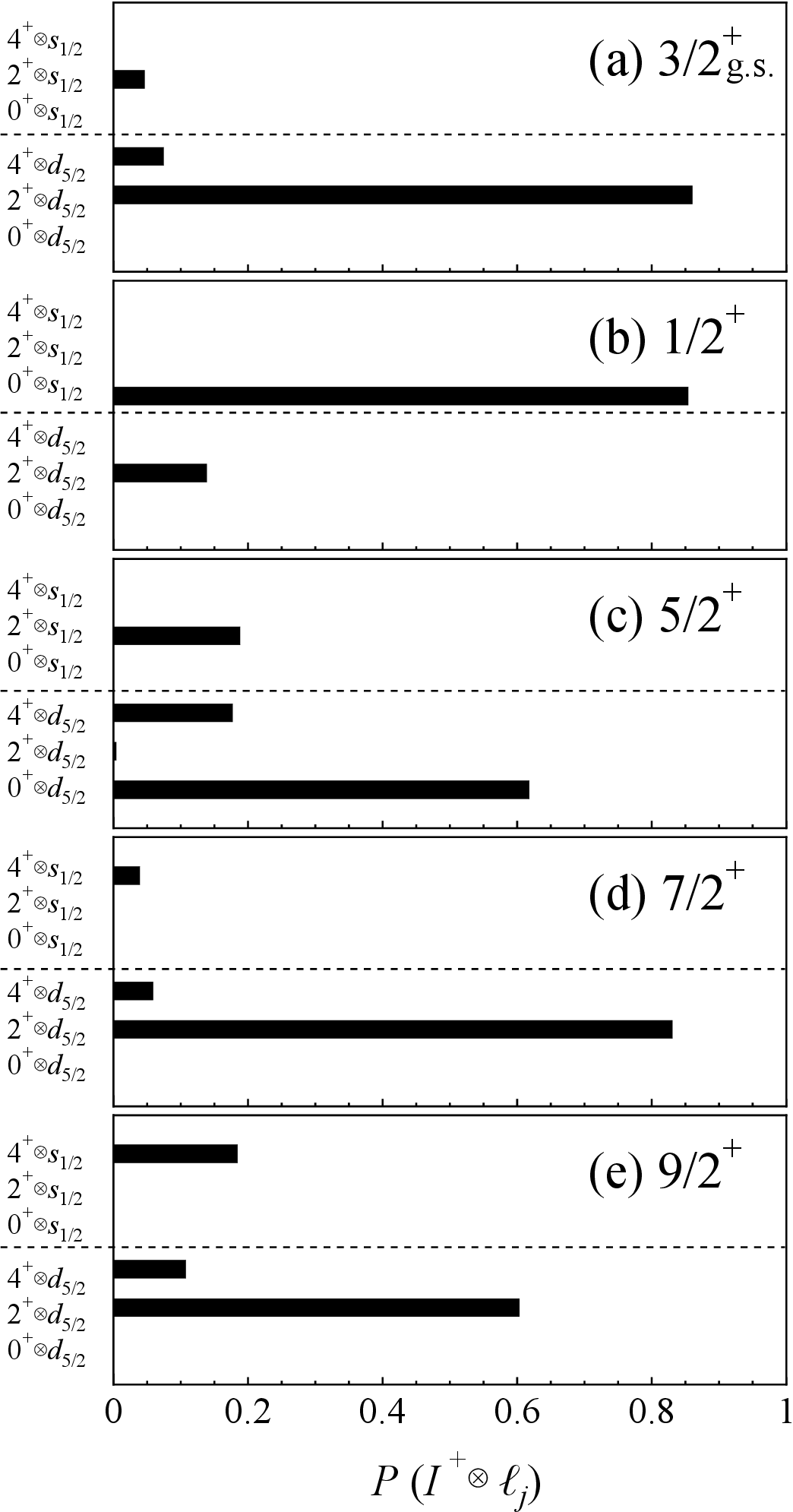}
\caption{
Probabilities of configurations in (a) $3/2^+$, (b) $1/2^+$, (c) $5/2^+$, (d) $7/2^+$, and (e) $9/2^+$ states.
The labels $I^+\otimes \ell_j$ on the vertical axis indicate the configurations (see text).
}
\label{fig:prob_allJ}
\end{figure}

Figure~\ref{fig:prob_allJ} shows the configuration probabilities for the low-lying states of $\nucl{17}C$.
We label channels by [$I^+\otimes \ell_j$], where $I$ is the spin of the $\nucl{16}{C}$ core and $\ell$ and $j$ are the orbital and total angular momenta of the valence neutron.
For the $3/2^+$, $5/2^+$, $7/2^+$, and $9/2^+$ states, the dominant valence-neutron component is $d_{5/2}$, corresponding to the [211~3/2] Nilsson orbital originating from $0d_{5/2}$. This pattern supports assigning these states to the $K^\pi=3/2^+$ rotational band.
In the $1/2^+$ state, the valence neutron mainly occupies $s_{1/2}$, corresponding to the [211~1/2] Nilsson orbital originating from $1s_{1/2}$.
Focusing on the core angular momentum, 
the $3/2^+$, $7/2^+$, and $9/2^+$ states are dominated by the core $2^+$ configuration.
The $\conf{0}{d}{5}$ component is absent in these states owing to angular momentum coupling constraints.
In contrast, the $1/2^+$ and $5/2^+$ states are built mainly on the core $0^+$ configuration, which contributes to their relatively low excitation energies.

\section{Inelastic scattering}\label{sec:inel}

As shown in the previous section, the dominant configurations of the low-lying states of $\nucl{17}{C}$ differ markedly: $\conf{2}{d}{5}$ for the $3/2^+$, $7/2^+$, and $9/2^+$ states; $\conf{0}{s}{1}$ for the $1/2^+$ state; and $\conf{0}{d}{5}$ for the $5/2^+$ state. To investigate how these structural properties 
are reflected in reaction observables, we employ proton inelastic scattering.

\begin{figure*}[tbp]
\includegraphics[width=0.98\textwidth,clip]{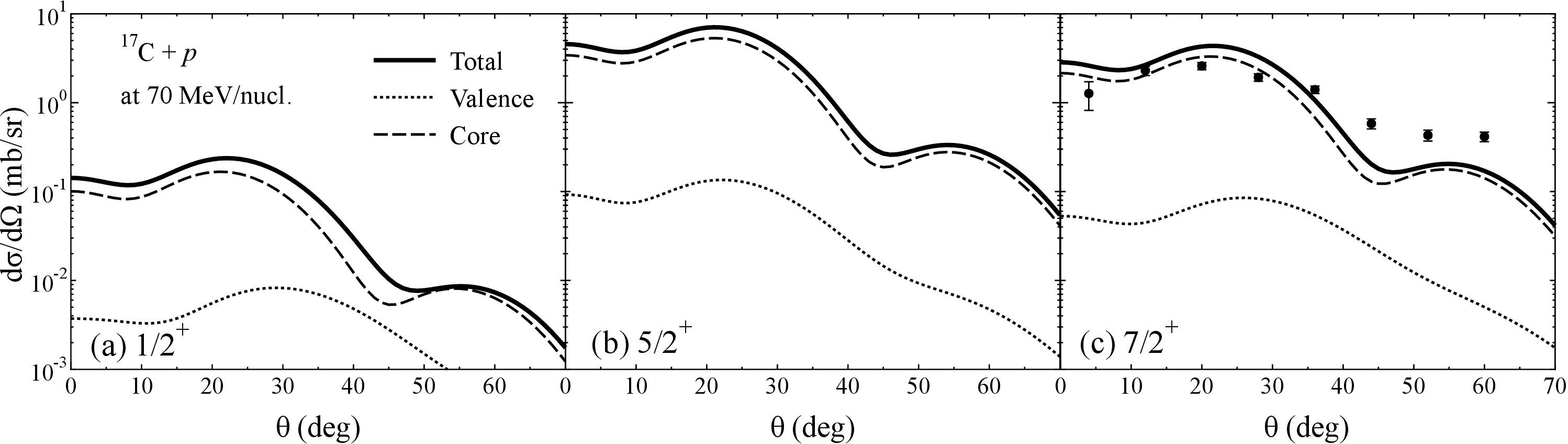}
\caption{Angular distributions for inelastic $^{17}$C+$p$ scattering at 70~MeV/nucleon populating the (a) $1/2^+$, (b) $5/2^+$, and (c) $7/2^+$ states.
Solid, dotted, and dashed curves show $d\sigma_{\mathrm{tot}}/d\Omega$, $d\sigma_{\mathrm{val}}/d\Omega$, and $d\sigma_{\mathrm{core}}/d\Omega$, respectively, as defined in Eqs.~(\ref{eq:sig_tot}) -- (\ref{eq:sig_core}).
Experimental data are taken from Ref.~\cite{Sat08}.}
\label{fig:xsec_all}
\end{figure*}

The calculated total inelastic cross sections for transitions from the ground state to the $1/2^+$, $5/2^+$, and $7/2^+$
states are 0.24, 6.71, and 4.29~mb, respectively. The transition to $1/2^+$ is strongly suppressed compared to the others.
This trend agrees with the experimental finding that the population ratio of the $1/2^+$ state 
to the $5/2^+$ state is at most one ninth~\cite{Ele05}.
Figure~\ref{fig:xsec_all} shows angular distributions for proton inelastic scattering [Eq.~(\ref{eq:sig_tot})]
at 70~MeV/nucleon to the (a) $1/2^+$, (b) $5/2^+$, and (c) $7/2^+$ states, together with the
valence-neutron and core contributions of Eqs.~(\ref{eq:sig_val}) and (\ref{eq:sig_core}), respectively.
As expected from the total inelastic scattering cross sections, the differential
cross sections for the $1/2^+$ state are much smaller than those for the $5/2^+$ and $7/2^+$ states.
Although experimental data are currently available only for the $7/2^+$ state, 
we reproduce them well.
In all cases, the core contribution dominates and is almost two orders of magnitude larger than the valence-neutron contribution.
Although the valence-neutron contribution exhibits a different diffraction pattern, 
its magnitude is minor and has little influence on the overall pattern.
We therefore focus on the core contribution to identify the suppression mechanism.

To clarify the role of core excitation, we focus on the core-driven contribution $T_{\mathrm{core}}^{J_f M_f, J_i M_i}$ to the $T$ matrix and decompose it as
\begin{align}
    &T_{\mathrm{core}}^{J_f M_f, J_i M_i} \notag \\
    =& \sum_{\lambda > 0, \mu}
    \Braket{\chi_{\Ve K}^{(-)}(\Ve R) | V^{(\lambda\mu)}_{\mathrm{c}p}({\Ve R}) | \chi_{\Ve K_0}^{(+)}(\Ve R)} \notag\\
    &\times
    (-1)^{J_i - \lambda + M_f}
    \begin{pmatrix}
        J_i & \lambda & J_f\\
        M_i & \mu     & -M_f
    \end{pmatrix}
    \sum_{\ell j I_i I_f} t^{J_f}_{\lambda;~\ell_j}(I_i \to I_f)
\end{align}
with
\begin{align}
    & t^{J_f}_{\lambda;~\ell_j}(I_i \to I_f)
    =\Braket{R^{(f)}_{\ell j I_f} | R^{(i)}_{\ell j I_i}}
    \Braket{\Phi_{J_f}^{\ell j I_f} || Y_\lambda(\orc) || \Phi_{J_i}^{\ell j I_i}},
\end{align}
where $R^{(i)}_{\ell j I_i}$ and $R^{(f)}_{\ell j I_f}$ are the radial wave functions of the valence neutron in the initial and final states, respectively.
The quantity $t^{J_f}_{\lambda;~\ell_j}(I_i \to I_f)$ gives the contribution of each channel, specified by the core configuration ($I_i\to I_f$) and the valence-neutron configuration ($\ell_j$), to the inelastic scattering.

\begin{table}[tbp]
    \centering
    \caption{
    Channel contributions from the core to quadrupole transitions in inelastic scattering for multipolarity $\lambda = 2$.
    Here, $J_f$ is the spin of the final state, $\ell_j$ specifies the valence-neutron configuration, and $I_i$ and $I_f$ are the $\nucl{16}{C}$ core spins in the initial and final states, respectively.
    }
    \label{tab:inel}
    \begin{ruledtabular}
    {\renewcommand{\arraystretch}{1.5}%
    \begin{tabular}{ccccD{.}{.}{-1}}
         $J_f$ & $\ell_j$ & $I_i$ & $I_f$ & \multicolumn{1}{r}{$t^{J_f}_{\lambda = 2;~ \ell_j}(I_i \to I_f)$}\\
         \hline
$1/2^+$ & $d_{5/2}$ & 2 & 2 & -0.073\\
        & $d_{5/2}$ & 4 & 2 &  0.053\\
\cline{2-5}
        & $s_{1/2}$ & 2 & 0 & -0.107\\
\hline
$5/2^+$ & $d_{5/2}$ & 2 & 0 &  0.410\\
        & $d_{5/2}$ & 2 & 2 & -0.010\\
        & $d_{5/2}$ & 2 & 4 &  0.233\\
        & $d_{5/2}$ & 4 & 2 &  0.002\\
        & $d_{5/2}$ & 4 & 4 &  0.052\\
\cline{2-5}
        & $s_{1/2}$ & 2 & 2 &  0.034\\
\hline
$7/2^+$ & $d_{5/2}$ & 2 & 2 &  0.377\\
        & $d_{5/2}$ & 2 & 4 &  0.123\\
        & $d_{5/2}$ & 4 & 2 & -0.008\\
        & $d_{5/2}$ & 4 & 4 & -0.013\\
\cline{2-5}
        & $s_{1/2}$ & 2 & 4 &  0.038\\
    \end{tabular}%
    }
   \end{ruledtabular}
\end{table}

Table~\ref{tab:inel} lists the contributions from individual channels, $t^{J_f}_{\lambda;~\ell_j}(I_i \to I_f)$, to the $T$ matrix for the quadrupole transition ($\lambda = 2$), which dominates the inelastic scattering.
The overall signs of the wave functions for each $J^\pi$ are chosen such that the largest contribution (in absolute value) to each reduced M1 matrix element listed in Table~\ref{tab:m1}  
below is positive.
The suppressed cross section for the $1/2^+$ state can be understood from the configurations of the ground state and the $1/2^+$ state.
For excitation to the $1/2^+$ state, $t^{J_f = 1/2}_{\lambda = 2;~ s_{1/2}}(2 \to 0)$ provides the largest contribution, even though $\conf{2}{s}{1}$ is only a minor component of the ground state.
The dominant configuration of the $1/2^+$ state, $\conf{0}{s}{1}$, differs from the dominant ground-state configuration, $\conf{2}{d}{5}$, in both the core and valence neutron parts.
In the present XDWBA treatment, the amplitude for inelastic scattering is written as a sum of one-step transition amplitudes driven by $V_{\mathrm{val}}$ and $V_{\mathrm{core}}$ in Eq.~\eqref{eq:Tfi-XDWBA}.
This one-step process can therefore change either the valence-neutron configuration or the core configuration, but not both simultaneously.
Consequently, a one-step transition cannot connect the dominant configurations of the initial and final states for the $1/2^+$ excitation.
In contrast, for excitation to the $5/2^+$ and $7/2^+$ states, the quadrupole transition connects the dominant component of the ground state to that of the final state, namely $\conf{0}{d}{5}$ for the $5/2^+$ state and $\conf{2}{d}{5}$ for the $7/2^+$ state.
As a result, $t^{J_f = 5/2}_{\lambda = 2;~ d_{5/2}}(2 \to 0)$ and $t^{J_f = 7/2}_{\lambda = 2;~ d_{5/2}}(2 \to 2)$ give the largest contributions to the scattering that populates the $5/2^+$ and $7/2^+$ states, respectively.
The absolute value of the dominant contribution $t^{J_f = 1/2}_{\lambda = 2;~s_{1/2}}(2 \to 0)$ in populating the $1/2^+$ state is approximately one fourth of the dominant contributions in populating the $5/2^+$ and $7/2^+$ states, and this reduction leads to a suppression of about one order of magnitude in the population of the $1/2^+$ state relative to the $5/2^+$ and $7/2^+$ states.

In a weakly bound system consisting of a deformed core and a valence neutron,
the structure is characterized by core-neutron configurations $[I^+\otimes \ell_j]$.
Enhancement or suppression of inelastic scattering then probes differences between the ground and excited state configurations.
Inelastic scattering can strongly populate states that share the dominant core configuration or the dominant valence-neutron configuration with the ground state.
In contrast, population is strongly suppressed when both the quantum numbers of
the dominant core configuration $I$ and the dominant valence-neutron configuration $(\ell,j)$ are different 
from those of the ground state.

The discussion above considers only one-step transitions.
Multi-step processes that change both the core configuration and the valence-neutron configuration 
are beyond the present calculation.
However, in Ref.~\cite{Lay16}, one-step and multi-step calculations
for the resonant breakup of $^{19}$C on a proton target at 70 MeV/nucleon were found to yield nearly identical results, suggesting that multi-step effects are small at this incident energy. In the present calculation, we
 find that one-step transitions driven by valence-neutron excitation are about two orders of magnitude smaller than those driven by core excitation. 
This hierarchy also suggests that multi-step contributions involving excitation of both the core and the valence neutron are small compared with the dominant one-step core excitations and do not affect the conclusions of the present calculation.

\section{Magnetic dipole transitions}\label{sec:BM1}

\begin{table}[tbp]
    \centering
    \caption{
    Reduced matrix elements for M1 transitions in units of $\mu_N$ and their main channel contributions.
    The first column gives the initial and final states for each transition. $I$ is the spin of the $\nucl{16}{C}$ core, $\ell$ is the orbital angular momentum of the valence neutron, and $j_i$ and $j_f$ denote the total angular momentum of the valence neutron in the initial and final states, respectively.
    }
    \label{tab:m1}
    \begin{ruledtabular}
    {\renewcommand{\arraystretch}{1.25}%
    \begin{tabular}{cccccD{.}{.}{-1}}
       $J_i \to J_f$  & $I$ & $\ell$ &$j_i$ & $j_f$ & \multicolumn{1}{r}{$D_{I\ell}^{J_i \to J_f}(j_i \to j_f)$}\\
       \hline
$1/2^+ \to 3/2^+$ & \multicolumn{4}{c}{total} & 0.516\\
\cline{2-6}
&	2	&	$d$	&	5/2	&	5/2	&	0.384	\\
&	2	&	$d$	&	5/2	&	3/2	&	0.026	\\
&	2	&	$d$	&	3/2	&	5/2	&	0.095	\\
&	2	&	$d$	&	3/2	&	3/2	&	0.007	\\
\hline
$5/2^+ \to 3/2^+$ & \multicolumn{4}{c}{total} & 0.620\\
\cline{2-6}
&	0	&	$d$	&	5/2	&	3/2	&	0.140	\\
\cline{2-6}
&	2	&	$s$	&	1/2	&	1/2	&	0.269	\\
&	2	&	$d$	&	5/2	&	5/2	&	-0.066	\\
&	2	&	$d$	&	5/2	&	3/2	&	0.012	\\
&	2	&	$d$	&	3/2	&	5/2	&	0.039	\\
&	2	&	$d$	&	3/2	&	3/2	&	-0.006	\\
\cline{2-6}
&	4	&	$d$	&	5/2	&	5/2	&	0.187	\\
&	4	&	$d$	&	3/2	&	5/2	&	0.041	\\
\hline
$7/2^+ \to 5/2^+$ & \multicolumn{4}{c}{total} & 0.472\\
\cline{2-6}
&	2	&	$d$	&	5/2	&	5/2	&	0.070	\\
&	2	&	$d$	&	5/2	&	3/2	&	0.159	\\
&	2	&	$d$	&	3/2	&	5/2	&	-0.001	\\
&	2	&	$d$	&	3/2	&	3/2	&	-0.002	\\
\cline{2-6}
&	4	&	$d$	&	5/2	&	5/2	&	0.207	\\
&	4	&	$d$	&	5/2	&	3/2	&	-0.022	\\
&	4	&	$d$	&	3/2	&	5/2	&	0.063	\\
&	4	&	$d$	&	3/2	&	3/2	&	-0.007	\\
\hline
$9/2^+ \to 7/2^+$ & \multicolumn{4}{c}{total} & 1.367\\
\cline{2-6}
&	2	&	$d$	&	5/2	&	5/2	&	0.849	\\
&	2	&	$d$	&	5/2	&	3/2	&	0.073	\\
\cline{2-6}
&	4	&	$s$	&	1/2	&	1/2	&	0.334	\\
&	4	&	$d$	&	5/2	&	5/2	&	-0.168	\\
&	4	&	$d$	&	5/2	&	3/2	&	0.065	\\
&	4	&	$d$	&	3/2	&	5/2	&	0.014	\\
&	4	&	$d$	&	3/2	&	3/2	&	-0.005	\\
\cline{2-6}
&	6	&	$d$	&	5/2	&	5/2	&	0.151	\\
&	6	&	$d$	&	3/2	&	5/2	&	0.048	\\
    \end{tabular}
    }
    \end{ruledtabular}
\end{table}

We now turn to M1 transitions as an electromagnetic probe of the same underlying configurations.
Table~\ref{tab:m1} summarizes the calculated M1 reduced matrix elements and their channel contributions 
[see Eq.~\eqref{eq:m1_chan}].
The $1/2^+ \to 3/2^+$, $5/2^+ \to 3/2^+$, and $7/2^+ \to 5/2^+$ transitions are suppressed relative to the $9/2^+ \to 7/2^+$ transition. Their reduced matrix elements are less than half of the $9/2^+ \to 7/2^+$ value.
This suppression occurs because the M1 operator does not connect the dominant components of the relevant states.
As we see in Fig.~\ref{fig:prob_allJ},
for $1/2^+ \to 3/2^+$, the dominant channels are $\conf{0}{s}{1}$ in the initial state and $\conf{2}{d}{5}$ in the final state.
The M1 operator cannot connect these channels because it conserves the $\nucl{16}{C}$ core configuration.
The $\conf{2}{d}{5} \to \conf{2}{d}{5}$ channel therefore provides the largest contribution, even though $\conf{2}{d}{5}$ is only a minor component of the initial state.

The same mechanism applies to $5/2^+ \to 3/2^+$ and $7/2^+ \to 5/2^+$.
The M1 operator cannot connect the dominant channels ($\conf{0}{d}{5} \to \conf{2}{d}{5}$ and $\conf{2}{d}{5} \to \conf{0}{d}{5}$, respectively) because the core configuration differs.
The largest contributions instead come from $\conf{2}{s}{1} \to \conf{2}{s}{1}$ for $5/2^+ \to 3/2^+$ and from $\conf{4}{d}{5} \to \conf{4}{d}{5}$ for $7/2^+ \to 5/2^+$.
Both channels are minor components of the relevant states.

In contrast, the $7/2^+$ and $9/2^+$ states share the dominant component $\conf{2}{d}{5}$, and the M1 operator connects it.
The $\conf{2}{d}{5}$ channel therefore dominates.
Its reduced matrix element is more than twice those of the other channels, which leads to a relatively enhanced M1 transition.

Finally, we compare our results with the experimental data~\cite{Sma15}.
The theoretical value $\bmt{5}{3} = 6.40 \times 10^{-2}~\mu_\mathrm{N}^2$ agrees well with the experimental value $7.12^{+1.27}_{-0.96} \times 10^{-2}~\mu_\mathrm{N}^2$.
Minor components, $\conf{4}{d}{5}$ and $\conf{2}{s}{1}$, contribute to the $5/2^+ \to 3/2^+$ transition.
In these components, the $\nucl{16}{C}$ core is rotationally excited, which shows that deformation is essential for the M1 transition.
In contrast, the theoretical value $\bmt{1}{3} = 0.133~\mu_\mathrm{N}^2$ exceeds the experimental value $1.04^{+0.03}_{-0.12} \times 10^{-2}~\mu_\mathrm{N}^2$ by about one order of magnitude.
This transition is sensitive to the $\conf{2}{d}{5}$ components in the $1/2^+$ and $3/2^+$ states.
The small experimental $\bmt{1}{3}$ value indicates a smaller $\conf{2}{d}{5}$ component in the $1/2^+$ state.
The $1/2^+$ state may therefore be closer to a pure $\conf{0}{s}{1}$ configuration, 
which is often associated with halo structures~\cite{Suz08}.
We, however, note that the suppression of the M1 transition arises from a mismatch 
in the angular momentum quantum numbers of the dominant components of the wave functions.
The dominant $\conf{0}{s}{1}$ component of the $1/2^+$ state does not contribute to the M1 matrix element, irrespective of its spatial extension.
Thus, although such suppression is related to the magnitude of the $s$-wave component,
it does not necessarily suggest a halo structure in the $1/2^+$ state.

\section{Conclusion}
\label{sec:conclusion}

In this work, we investigate the low-lying structure, proton inelastic scattering, and M1 transitions of $^{17}$C within the PRM and the XDWBA in a consistent manner.
We use the same PRM wave functions for both proton inelastic scattering and M1 transitions.

The low-lying states of $^{17}$C have distinct core configurations and valence-neutron configurations.
The $3/2^+$, $7/2^+$, and $9/2^+$ states are dominated by $\conf{2}{d}{5}$, whereas the $1/2^+$ and $5/2^+$ states are dominated by $\conf{0}{s}{1}$ and $\conf{0}{d}{5}$, respectively.
These dominant configurations control the suppression patterns in proton inelastic scattering and M1 transitions.

Our proton inelastic scattering calculation reproduces the suppressed population of the $1/2^+$ state and the strong population of the $5/2^+$ and $7/2^+$ states.
The $3/2^+$ ground state and the $1/2^+$ state differ in both the core and valence-neutron configurations, and a one-step transition changes only one of them.
This mismatch suppresses the $1/2^+$ excitation.

Both the $1/2^+ \to 3/2^+$ and $5/2^+ \to 3/2^+$ M1 transitions are hindered.
In the present model, the M1 operator conserves the $\nucl{16}{C}$ core configuration and induces neither excitation nor de-excitation of the core.
The dominant components of the initial and final states are therefore not connected directly, and minor components provide the main contributions.

Although the operators relevant to proton inelastic scattering and the M1 transitions are different, the underlying suppression mechanism is common to both: transitions between the dominant
components of the initial and final states are forbidden by the respective selection rules.
In this sense, they provide complementary probes of configuration mixing induced by core deformation.

\appendix

\section{Quadrupole deformation parameter consistent with moment of inertia}
\label{sec:moment-inertia}
We derive the moment of inertia of a nucleus with mass number $A$ as a function of the quadrupole deformation parameter $\beta_2$ under a uniform density distribution with a sharp cutoff.
We then determine the value of $\beta_2$ that reproduces the adopted moment of inertia for the chosen sign of $\beta_2$.

With the nuclear radius $R_0 = 1.2~\mathrm{fm}\times A^{1/3}$, we define the nucleon number density distribution $\rho$ as
\begin{align}
\rho(\beta_2; r,\theta)
&=\rho_0\Theta\left( R(\beta_2; \theta)-r\right), \label{eq:deformed-surface}
\\
R(\beta_2; \theta)
&=R_0 c_v(\beta_2)
\left[1+\beta_2Y_{20}(\theta)\right],
\label{eq:sharp-density}
\end{align}
where $\rho_0 = A / (4 \pi R_0^3 / 3)$ is the saturation number density and $\Theta$ is the step function.
We introduce $c_v(\beta_2)$ to conserve the mass number,
\be
\int \rho(\beta_2; r,\theta) d{\Ve r} = A,
\ee
which gives
\be
c_v(\beta_2)
=\left(1+\frac{3\beta_2^2}{4\pi}
+\frac{\sqrt{5}\beta_2^3}{28\pi^{3/2}}
\right)^{-1/3}.
\label{eq:cv}
\ee

Assuming axial symmetry, we write the moment of inertia as
\be
\mathcal{J}(\beta_2)
= m_N \int\rho(\beta_2; r,\theta)\left(y^2+z^2\right) d{\Ve r},
\label{eq:Jx-rigid}
\ee
where $m_N$ is the nucleon mass.
Substituting Eqs.~\eqref{eq:deformed-surface}, \eqref{eq:sharp-density},  and \eqref{eq:cv} into Eq.~\eqref{eq:Jx-rigid} yields
\begin{align}
\mathcal{J}(\beta_2)
=~&
\frac{2}{5}A m_N R_0^2c_v^5(\beta_2)
\left(1+\frac{1}{4}\sqrt{\frac{5}{\pi}}\beta_2
+\frac{20}{7\pi}\beta_2^2\right.
\nonumber\\
&\left.
+\frac{5\sqrt{5}}{8\pi^{3/2}}\beta_2^3
+\frac{1075}{1232\pi^2}\beta_2^4
+\frac{3925\sqrt{5}}{64064\pi^{5/2}}\beta_2^5
\right).
\label{eq:Jx-beta}
\end{align}

\section{M1 transition strength in a two-cluster system}
\label{sec:grel}
We formulate the M1 transition operator for a system of two clusters, a core and a valence neutron.
We decompose it into the internal contributions of the clusters and the contribution from their relative motion.

\subsection{Decomposition of the M1 operator}
\label{sec:DcmpM1_many}
Following Ref.~\cite{Rin80}, we define the M1 operator $M_{1\mu}$ as 
\begin{align}
M_{1\mu}
=& \mu_N \left( \Ve{M}_1^{(s)} + \Ve{M}_1^{(\ell)} \right) \cdot \Ve{\mathcal{X}}_\mu, \label{eq:M1-def-app}\\ 
\Ve{M}_1^{(s)} =& \sum_i g_s^{(i)} {\Ve s}_i,\qquad \Ve{M}_1^{(\ell)} = \sum_i g_\ell^{(i)} {\Ve \ell}_i,\\
\Ve{\mathcal{X}}_\mu =& \nabla r Y_{1\mu}(\theta, \phi)
\end{align}
where $(g_s^{(i)}, g_\ell^{(i)}) = (5.5855, 1)$ for protons and $(-3.8256, 0)$ for neutrons.
The operators $\Ve s_i$ and $\Ve \ell_i$ are the spin and orbital angular momentum of nucleon $i$, respectively.
The quantity $\Ve{\mathcal{X}}_\mu$ does not depend on the particle index $i$.

We consider a system of two clusters, $C_1$ and $C_2$.
In the center-of-mass frame, the orbital term $\Ve{M}^{(\ell)}_1$ takes the form
\begin{equation}
\Ve{M}^{(\ell)}_1
=\sum_i \left[ g_\ell^{(i)}({\Ve r}_i-{\Ve R})
\times
\left({\Ve k}_i - \frac{{\Ve K}}{A}\right)\right].
\label{eq:Ml-cluster-1}
\end{equation}
Here, $\Ve r_i$ and $\Ve k_i$ are the coordinate and wave number operators, respectively, and $\Ve R$ and $\Ve K$ are the center-of-mass coordinate and the total wave number of the system, respectively.
We introduce the center-of-mass coordinates of the clusters, ${\Ve R}_1$ and ${\Ve R}_2$, and the relative coordinate ${\Ve r}={\Ve R}_1-{\Ve R}_2$.
With the corresponding momenta ${\Ve K}_1$ and ${\Ve K}_2$, we define the relative momentum as $\Ve k = (A_1 A_2 / A)({\Ve K}_1 / A_1 - {\Ve K}_2 / A_2)$, where $A_1$ and $A_2$ are the mass numbers of $C_1$ and $C_2$.

Rearranging Eq.~(\ref{eq:Ml-cluster-1}) gives
\begin{align}
\Ve{M}^{(\ell)}_1 =& ~\Ve{M}^{(\ell)}_{1, C_1} + \Ve{M}^{(\ell)}_{1, C_2} + g_\ell^{(\mathrm{rel})} {\Ve \ell},\\
\Ve{M}^{(\ell)}_{1, C_n} =& \sum_{i\in C_n}\left[g_\ell^{(i)}({\Ve r}_i-{\Ve R}_n)
\times\left({\Ve k}_i - \frac{{\Ve K}_n}{A_n}\right)\right]\quad (n = 1, 2),\\
g_\ell^{(\mathrm{rel})} =& \frac{A_1 A_2}{A}\left(\frac{Z_1}{A_1^2}+\frac{Z_2}{A_2^2}\right).
\end{align}
Here, $\Ve{\ell} = \Ve r \times \Ve k$ is the relative orbital angular momentum, and $Z_n$ is the proton number of cluster $n$.
We assume that the centers of mass of protons and neutrons coincide within each cluster.

For a system consisting of a core and one valence neutron, we take $C_1$ as the core and $C_2$ as the valence neutron.
The internal orbital term of $C_2$, $\Ve{M}^{(\ell)}_{1,C_2}$, vanishes.
We then write the M1 operator as
\begin{align}
M_{1\mu}
=& M^{(n)}_{1\mu} + M^{(\mathrm{c})}_{1\mu}, \label{eq:M1-16Cn-final}\\
M^{(n)}_{1\mu}
=& \sqrt{\frac{3}{4\pi}}\,\mu_N \left( g_s^{(n)}\,s^{(1)}_\mu + g_\ell^{(\mathrm{rel})}\,\ell^{(1)}_\mu \right),\label{eq:M1-valence}\\
M^{(\mathrm{c})}_{1\mu}
=& \sqrt{\frac{3}{4\pi}}\,\mu_N \sum_{i\in C_1} \left( g_s^{(i)} {s}^{(1)}_{i\mu} + g_\ell^{(i)} {\ell}^{(1)}_{i\mu} \right),
\end{align}
where $s^{(1)}_\mu$ and $\ell^{(1)}_\mu$ are rank-1 spherical tensors for the neutron spin and the relative orbital angular momentum between the core and the valence neutron, respectively,
and $g_s^{(n)}$ is the neutron spin $g$ factor.
The tensors $s^{(1)}_{i\mu}$ and $\ell^{(1)}_{i\mu}$ act on nucleon $i$ in the core.

\subsection{Reduced matrix element of the M1 operator for a valence neutron}
\label{sec:appendix-M1}

We present explicit expressions for the reduced matrix elements of the M1 operator for the valence neutron [Eq.~\eqref{eq:M1-valence}].
Let $J_i$ and $J_f$ be the total angular momenta of the initial and final states, respectively.
Let $R^{(i)}_{\ell j I}$ and $R^{(f)}_{\ell j I}$ be the corresponding radial wave functions in the $\{\ell j I\}$ channel [see Eq.~\eqref{eq:tot-wf-17C}].
The reduced matrix element $\mathcal{M}(\mathrm{M1})$ is
\begin{align}
    \mathcal{M}(\mathrm{M1}) =& \sum_{\ell j I \ell' j' I'} \Braket{R^{(f)}_{\ell j I} | R^{(i)}_{\ell' j' I'}}
    \Braket{ \Phi_{\ell j I}^{J_f} || M_{1}^{(n)} || \Phi_{\ell' j' I'}^{J_i} } \notag\\
    =& \sum_{\ell j \ell' j' I} \Braket{R^{(f)}_{\ell j I} | R^{(i)}_{\ell' j' I}}
    \Braket{ \Phi_{\ell j I}^{J_f} || M_{1}^{(n)} || \Phi_{\ell' j' I}^{J_i} }, \label{eq:reduced_m1}
\end{align}
where we use the fact that $M_{1}^{(n)}$ does not act on the core.
The radial dependence enters through the overlap $\Braket{R^{(f)}_{\ell j I} | R^{(i)}_{\ell' j' I}}$.

We define the spin and orbital factors, $m^{(s)}_{\ell j \ell' j'}$ and $m^{(\ell)}_{\ell j \ell' j'}$, by
\begin{align}
    m^{(s)}_{\ell j \ell' j'} &= \Braket{ \mathcal{Y}_{\ell j} || s^{(1)} || \mathcal{Y}_{\ell' j'} },\\
    m^{(\ell)}_{\ell j \ell' j'} &= \Braket{ \mathcal{Y}_{\ell j} || \ell^{(1)} || \mathcal{Y}_{\ell' j'} },
\end{align}
where $\mathcal{Y}_{\ell j}$ is the spin angular function obtained by coupling the valence neutron spin to its orbital angular momentum.
These factors can be expressed in terms of Wigner $6j$ symbols as
\begin{align}
m^{(s)}_{\ell j \ell' j'} =& ~(-1)^{\ell + j - \frac{1}{2}}\sqrt{(2j+1)(2j'+1)}\notag\\
&\quad \times\sqrt{\frac{3}{2}}
\begin{Bmatrix}
\frac12 & j & \ell \\
j' & \frac12 & 1
\end{Bmatrix}
\delta_{\ell \ell'},\label{eq:Msp_s}\\
m^{(\ell)}_{\ell j \ell' j'}
=& ~(-1)^{\ell + j' - \frac{1}{2}}\sqrt{(2j+1)(2j'+1)}\notag\\
& \quad\times\sqrt{\ell(\ell+1)(2\ell+1)}
\begin{Bmatrix}
\ell & j & \frac12 \\
j' & \ell & 1
\end{Bmatrix}
\delta_{\ell \ell'}.\label{eq:Msp_l}
\end{align}

Substituting Eqs.~\eqref{eq:Msp_s} and \eqref{eq:Msp_l} into Eq.~\eqref{eq:reduced_m1} and carrying out the angular-momentum coupling, we obtain
\begin{align}
&\mathcal{M}(\mathrm{M1}) = \sum_{ j j' \ell I} D_{I\ell}^{J_i \to J_f} (j' \to j),\\
   & D_{I\ell}^{J_i \to J_f} (j' \to j) \notag\\
   =&  
    ~\mu_N(-1)^{j + I + J_i + 1} \sqrt{(2J_i + 1)(2J_f + 1)} 
    \begin{Bmatrix}
j & J_f & I \\
J_i & j' & 1
\end{Bmatrix}
\nonumber\\
&\quad\times
\sqrt{\frac{3}{4\pi}}
  \Braket{R^{(f)}_{\ell j I} | R^{(i)}_{\ell j' I}} \left( g_s^{(n)}m^{(s)}_{\ell j \ell j'} + g_\ell^{(\mathrm{rel})} m^{(\ell)}_{\ell j \ell j'}\right).\label{eq:m1_chan}
\end{align}

\begin{acknowledgments}
This work was partly supported by the Japan Society for the Promotion of Science (JSPS) KAKENHI Grant Nos.
JP23K22485, JP25K01005, JP25K07285,  JP26K00703, JP26K07076, JP26K07095,
and JSPS Bilateral Program No. JPJSBP120247715.
\end{acknowledgments}

\bibliographystyle{apsrev4-1}
\bibliography{./ref17C}

\end{document}